\documentclass[10pt,journal, comsoc]{IEEEtran}
\IEEEoverridecommandlockouts

\usepackage{graphicx}
\usepackage{float}
\usepackage{algorithm}
\usepackage{algpseudocode}
\usepackage{amsfonts,amsmath,amssymb}
\usepackage{indentfirst}
\usepackage{multirow}
\usepackage[table,xcdraw]{xcolor}
\usepackage{lscape}
\usepackage{placeins}
\usepackage{tabularx}
\usepackage{array}
\usepackage{dsfont}
\usepackage{booktabs}
\usepackage{array}
\usepackage{braket}
\usepackage{tikz}
\usepackage{subcaption}
\usepackage{enumitem}

\usepackage{makecell}
\usepackage[T1]{fontenc}
\usepackage[hidelinks]{hyperref}

\usetikzlibrary{arrows.meta,automata}

\def\BibTeX{{\rm B\kern-.05em{\sc i\kern-.025em b}\kern-.08em 
    T\kern-.1667em\lower.7ex\hbox{E}\kern-.125emX}}

\begin{document}

\title{Parallel Entanglement Buffering with Staged Purification for Quantum Networks}

\author{
    \IEEEauthorblockN{
        Tanay Kale\IEEEauthorrefmark{1},
        Robert J. Hayek\IEEEauthorrefmark{1}\IEEEauthorrefmark{2},
        Joaquin Chung\IEEEauthorrefmark{2},
        Prem Kumar\IEEEauthorrefmark{1},
        Rajkumar Kettimuthu\IEEEauthorrefmark{2},
        Igor Kadota\IEEEauthorrefmark{1}\\
    }
    \IEEEauthorblockA{
        \IEEEauthorrefmark{1}Department of Electrical and Computer Engineering, Northwestern University, Evanston, USA \\
        Email: tanaykale@u.northwestern.edu, \{robert.hayek, kumarp, kadota\}@northwestern.edu\\
    }
    \IEEEauthorblockA{
        \IEEEauthorrefmark{2}Data Science and Learning, Argonne National Laboratory, Lemont, USA \\
        Email: \{rhayek, chungmiranda, kettimut\}@anl.gov
    }
}

\maketitle

\begin{abstract}
    Entanglement buffering can reduce application waiting times, but stored pairs lose fidelity and cannot be consumed during purification. We develop the $mGnB$ architecture, which organizes quantum memories into parallel buffers, and staged DEJMPS, which purifies background pairs and limits simultaneous purification of pairs stored for consumption. We also develop a circuit timing framework that derives entanglement demand from distributed circuit mappings, gate durations, and operation dependencies during distributed execution. Using SeQUeNCe, we evaluate twelve workload configurations derived from eight circuits. We show that, under fixed memory budgets, a single buffer can be faster without purification, whereas parallel buffers can reduce execution time when purification is frequent. For $4G3B$ at maximum purification attempt probabilities, staged DEJMPS reduces estimated circuit execution time by $15.8$--$30.8\%$ relative to regular DEJMPS while maintaining comparable mean consumed-pair fidelity. It also meets $49.5\%$ of performance targets derived from regular DEJMPS using fewer memories.
\end{abstract}

\section{Introduction}
\label{sec:intro}

Quantum networks allow quantum nodes to share entanglement, enabling applications such as secure communication, distributed quantum computing, and distributed quantum sensing~\cite{dahlberg2019link,ekert1991quantum,main2025distributed,zhuang2018distributed,wehner2018quantum}. For example, in distributed quantum computing, entangled pairs are consumed to perform remote quantum operations. Applications also require high-fidelity entanglement. Fidelity measures how closely the quantum state of a pair matches the desired entangled state, and low-fidelity pairs can introduce errors into remote quantum operations~\cite{main2025distributed}. Moreover, delays in obtaining an entangled pair can stall both the requesting operation and subsequent operations that depend on it. Thus, supplying high-fidelity entangled pairs with low latency is an important challenge in quantum networking.

Entangled pairs can be generated in response to application requests (reactive generation) or before they are requested (proactive generation). Under reactive generation, an application may have to wait through several generation attempts before obtaining an entangled pair. Proactive generation and storage of entangled pairs, known as entanglement buffering, can reduce waiting times by allowing generation to proceed while applications perform other operations. Other approaches to reducing entanglement delivery latency include multipath routing~\cite{pant2019routing} and the selection of node pairs for entanglement predistribution~\cite{ghaderibaneh2022predistribution}. Kolar et al.~\cite{zhan2025acp} proposed adaptive continuous entanglement generation, which Zhan et al.~\cite{zhan2025acp_simulation} subsequently implemented and evaluated in the SeQUeNCe quantum network simulator. In general, the number of pairs that can be stored in a node is limited by the available quantum memories, and stored pairs lose fidelity over time due to decoherence~\cite{davies2024buffering,inesta_entanglement_2026,liu2025codesign}. 

Entanglement purification can improve the fidelity of stored pairs~\cite{kalb2017distillation}. Two such protocols are BBPSSW (Bennett, Brassard, Popescu, Schumacher, Smolin, and Wootters)~\cite{bennett1996purification} and DEJMPS (Deutsch, Ekert, Jozsa, Macchiavello, Popescu, and Sanpera)~\cite{deutsch1996privacy}. Both use local quantum operations and classical communication (LOCC) to combine two entangled pairs. If purification succeeds, one pair is retained with potentially higher fidelity. If it fails, both pairs are discarded. Entanglement buffering allows purification to be performed before application requests arrive. However, pairs undergoing purification are unavailable for application consumption until the protocol terminates~\cite{mobayenjarihani2023optimistic,vasan2025purification}. Furthermore, if purification fails and no other pair is available, the application must wait for another entangled pair. Therefore, deciding when to attempt purification and which pairs to purify is an important problem. 
Previous work has investigated optimal purification timing~\cite{zang2025optimal} and the allocation of purification resources among concurrent entanglement requests~\cite{xiao2024purification}. For quantum networks that support entanglement buffering, another important question is how to keep stored pairs available for application consumption while other pairs undergo purification.

The organization of quantum memories also affects the availability of entangled pairs. Previous work has investigated dedicated communication buffers that allow entanglement generation and application execution to proceed concurrently~\cite{wu2023qucomm}. Liu et al.~\cite{liu2025codesign} combined entanglement buffering with adaptive scheduling of remote quantum gates. Davies et al.~\cite{davies2024buffering} introduced the $1G1B$ buffering architecture, consisting of an application-facing memory ($G$) that stores entanglement for consumption and a background memory ($B$) used to generate fresh entanglement. I\~nesta et al.~\cite{inesta_entanglement_2026} extended this architecture to multiple background memories ($1GnB$), enabling parallel entanglement generation. They also identified the operation of parallel $1GnB$ buffers as a direction for future work, but did not investigate how to allocate a fixed number of memories across these buffers or how to coordinate purification among them. Both studies~\cite{davies2024buffering,inesta_entanglement_2026} developed analytical models of entanglement availability and consumed-pair fidelity, with I\~nesta et al. additionally using discrete-event simulation to validate their analytical results. These models do not explicitly account for purification duration and thus do not capture the temporary unavailability of pairs undergoing purification. Elsayed et al.~\cite{elsayed2024tradeoff} investigated the trade-off between consumed-pair fidelity and request waiting time using a Markov chain model. In all three studies, entanglement requests are modeled independently of application execution and thus do not capture the effect of network performance on entanglement demand, which arises when delays in serving one request postpone subsequent requests.

In this work, we develop and evaluate a parallel entanglement buffering system using SeQUeNCe~\cite{wu2021sequence}, an established, open-source, full-stack quantum network simulator. Our simulations account for entanglement generation and purification times, classical communication delays, and decoherence. We also develop a circuit timing framework that combines distributed circuit mappings with gate durations derived from hardware models to determine when applications will request entangled pairs. By accounting for operation dependencies during network simulation, the framework captures how delays in serving entanglement requests affect the timing of subsequent requests. Our main contributions are as follows:

\begin{enumerate}
    \item We develop and evaluate the $mGnB$ architecture, comprising $m$ parallel buffering lanes, each with one memory assigned the application-facing role ($G$) and $n$ memories assigned the background role ($B$). We find that under fixed memory budgets, additional background storage can be preferable without purification, whereas parallel buffering can reduce application waiting times when purification is frequent.

    \item We introduce staged DEJMPS, which separates purification of $B$ pairs from purification involving $G$ pairs and limits simultaneous reservations of $G$ memories for purification. For $4G3B$ at maximum purification attempt probabilities, staged DEJMPS reduces estimated circuit execution time by $15.8$--$30.8\%$ relative to regular DEJMPS across twelve workload configurations, with comparable mean consumed-pair fidelity under identical memory allocations.
    
    \item We develop a circuit timing framework that derives entanglement request timings from distributed circuit mappings and hardware-derived gate durations, accounting for how entanglement delivery delays affect subsequent operations and requests. The framework can be used to evaluate entanglement distribution policies independently of our proposed buffering mechanisms.
    
    \item We implement our buffering mechanisms and circuit timing framework using SeQUeNCe, contributing DEJMPS purification and reservation-specific resource management rules to the open-source simulator. We evaluate twelve workload configurations derived from eight quantum circuits. All simulation data, circuit data, and source code will be made publicly available upon publication.
\end{enumerate}

The remainder of this paper is organized as follows. Section~\ref{sec:architecture} describes the buffering architecture and purification policies. Section~\ref{sec:det} presents the implementation. Section~\ref{sec:results} describes our experimental methodology and discusses our results, and Section~\ref{sec:conclusion} concludes the paper.
\section{Entanglement Buffering Architecture and Policies}
\label{sec:architecture}

In this section, we first describe how quantum memories are organized in existing entanglement buffering architectures and in our parallel buffering architecture. We then describe the buffering and purification policies considered in this work, including our proposed staged DEJMPS policy.

\subsection{Memory Architecture}
\label{subsec:memory_architecture}

We consider a quantum network with proactive entanglement generation, where applications consume entangled pairs through communication qubits. Each communication qubit is served by a dedicated set of memories used for entanglement generation, storage, and purification. 

\begin{figure}[!t]
    \centering
    \includegraphics[width=0.8\columnwidth,trim=0cm 0cm 0cm 0cm,clip]{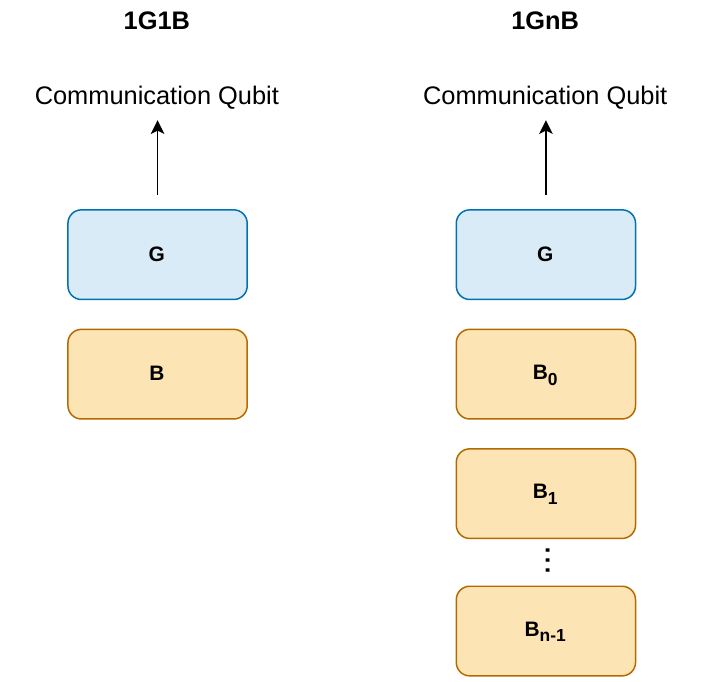}
    \caption{Memory organization at one node in the $1G1B$~\cite{davies2024buffering} and $1GnB$~\cite{inesta_entanglement_2026} buffering architectures. The application-facing memory ($G$) stores entanglement for consumption, while the background memories ($B$) are used to generate fresh entanglement.}
    \label{fig:1G1B1GnB}
\end{figure}

Figure~\ref{fig:1G1B1GnB} shows the $1G1B$~\cite{davies2024buffering} and $1GnB$~\cite{inesta_entanglement_2026} memory architectures. Both use a single application-facing memory ($G$) to store entanglement for consumption, with one and $n$ background memories ($B$), respectively, used for entanglement generation and purification. Although additional background memories provide more opportunities for entanglement generation and purification, both architectures rely on a single $G$ memory to serve application requests.

\begin{figure*}[!t]
    \centering
    \setlength{\abovecaptionskip}{4pt}
    \begin{subfigure}[b]{0.41\linewidth}
        \centering
        \includegraphics[width=\linewidth]{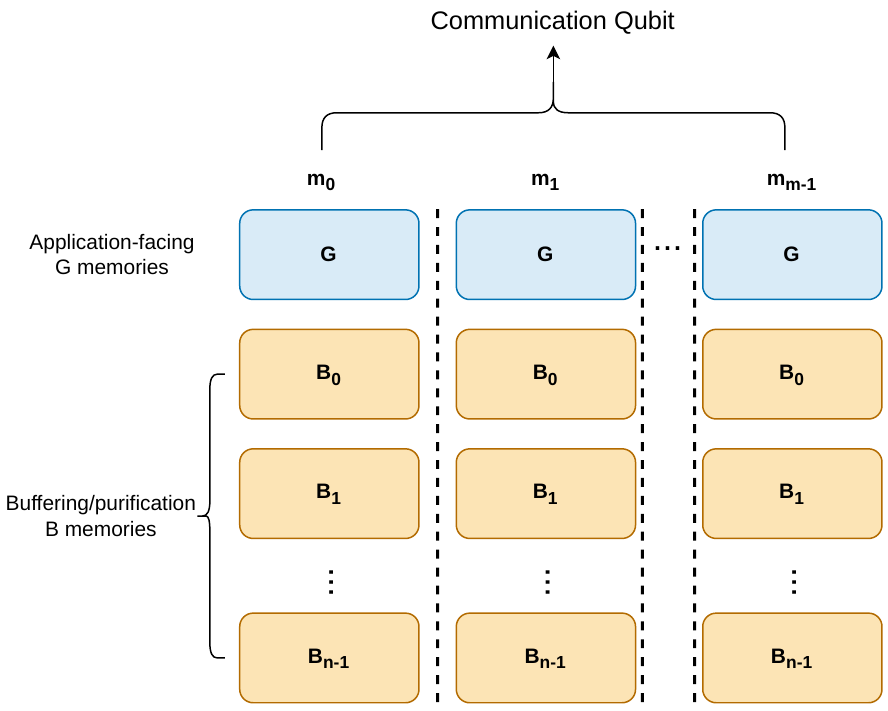}
        \caption{}
        \label{fig:mGnB}
    \end{subfigure}
    \hspace{2em}
    \begin{subfigure}[b]{0.41\linewidth}
        \centering
        \includegraphics[width=\linewidth]{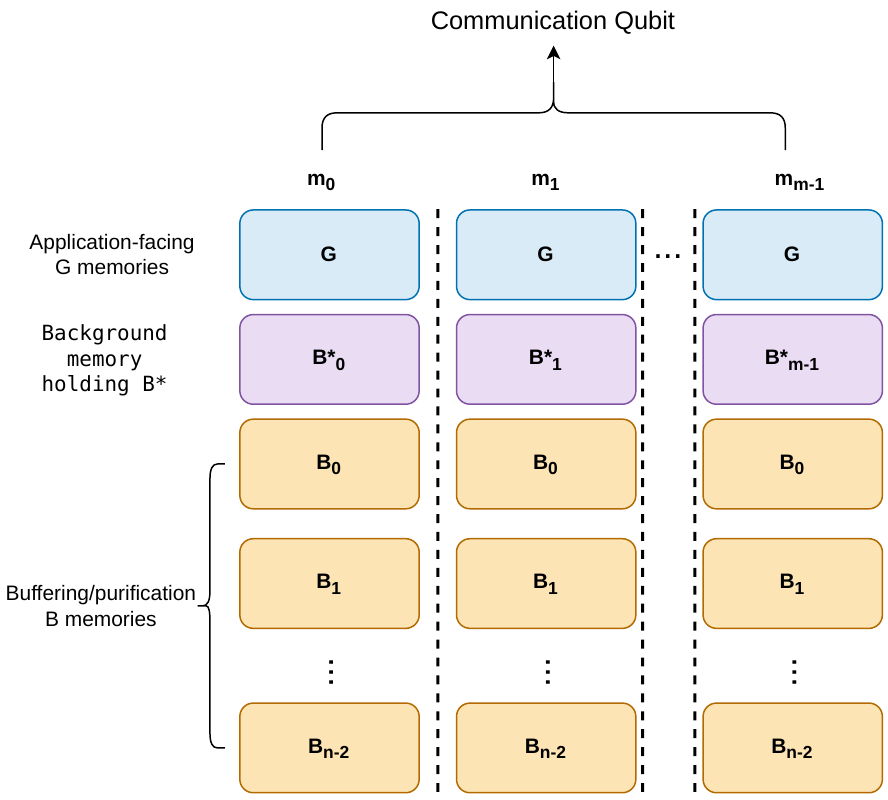}
        \caption{}
        \label{fig:mGnBStaged}
    \end{subfigure}
    \caption{Memory organization for one communication qubit at one node. (a) The $mGnB$ architecture consists of $m$ parallel buffering lanes, each with one $G$ memory and $n$ background memories. (b) Under staged DEJMPS, a successfully purified background pair is designated $B^*$ for subsequent purification of the $G$ pair. The $G$ and $B$ labels represent logical memory roles rather than fixed physical assignments. Both configurations use the same number of physical memories.}
    \label{fig:mGnB_overall}
\end{figure*}

In this paper, we investigate the $mGnB$ architecture, shown in Fig.~\ref{fig:mGnB_overall}(a), in which each communication qubit is served by $m$ parallel buffering lanes. Each lane comprises one $G$ memory and $n$ $B$ memories. Thus, each communication qubit requires $m(n+1)$ memories per node. The number of communication qubits, $C$, is specified independently of $m$ and $n$. For a node with $C$ communication qubits using the same values of $m$ and $n$, the total memory allocation is $M=Cm(n+1)$, where $C,m,n\geq1$ are integers. We index the lanes by $\ell\in\{0,\dots,m-1\}$ and the background memories within each lane as $B_i$ for $i\in\{0,\dots,n-1\}$.

Entanglement generation is attempted using available $B$ memories, i.e., $B$ memories without a pair, independently of application consumption requests. A pair stored in corresponding $G$ or $B$ memories at the two nodes is referred to as a $G$ or $B$ pair, respectively. A stored pair is eligible if it has not expired and its memories are not being used for another operation, e.g., purification. Pairs expire and are discarded when either memory reaches its configured storage-time limit, as described in Section~\ref{subsec:network_model}. 

We treat $G$ and $B$ as logical memory roles rather than fixed physical assignments. Thus, a fixed allocation of physical memories can support different buffering architectures by changing $m$ and $n$. Within each lane, memory roles can be exchanged without transferring the stored quantum states between physical memories. When a lane's $G$ memory is empty, a selected eligible pair from one of the $B$ memories is promoted to $G$ by exchanging the memory roles at both nodes. We assume that this logical role reassignment takes negligible time.

An application request can be served by any eligible $G$ pair in the lanes associated with the requesting communication qubit. The application waits if no such pair is available. When multiple lanes contain eligible $G$ pairs, a lane-selection policy determines which pair is supplied to the application. 

We consider three lane-selection policies: lowest-valid-index, round-robin, and most-recent. The lowest-valid-index policy chooses the eligible lane with the lowest index. Round-robin selection serves requests from eligible lanes in cyclic order, while most-recent selection chooses the lane whose eligible $G$ pair was most recently generated or successfully purified~\cite{inesta_entanglement_2026}. Parallel lanes allow entanglement requests to be served while other lanes replenish or purify their stored pairs. Which pairs remain available for consumption depends on the buffering and purification policies.

\subsection{Existing Buffering and Purification Policies}
\label{subsec:buffering_policies}
Regular (single-step) purification policies considered for $1G1B$ and $1GnB$~\cite{davies2024buffering,inesta_entanglement_2026} use a purification attempt probability $q$, which determines whether purification is attempted, not whether it succeeds. We adopt this approach within each lane of $mGnB$. When a new eligible $B$ pair becomes available and an eligible $G$ pair is present, purification is attempted with probability $q$, provided no purification is active within the lane. With probability $1-q$, the background pair is discarded.

While regular purification uses one background pair per attempt, multiple background memories allow successive purification steps involving several pairs. Following the purification ordering considered in~\cite{inesta_entanglement_2026}, we also consider fixed-depth concatenated purification. A sequence of depth $k$ requires $k$ eligible $B$ pairs and one eligible $G$ pair and is initiated with probability $q$. The first two background pairs are purified, and, upon success, the resulting pair is purified with the next background pair. This process continues until a single background pair remains, which is then used to purify the $G$ pair. The $G$ memory remains reserved throughout the sequence. We evaluate the unflagged variant of concatenated purification~\cite{inesta_entanglement_2026}, in which failure at any stage terminates the sequence and causes the $G$ pair to be discarded, including when the failure occurs during background purification.

Under regular and concatenated purification, surplus background pairs are discarded after promotion and when purification inputs are selected. Under regular purification, background pairs arriving during active purification are also discarded, since only one purification can be active within a lane at a time.

Both regular and concatenated purification can operate independently within each lane of $mGnB$. However, without coordination between lanes, simultaneous purifications may reserve all $G$ memories serving a communication qubit. Furthermore, reserving the $G$ memory throughout concatenated purification prevents consumption of the $G$ pair even during purification involving only background memories. To address these challenges, we propose staged DEJMPS. 

\subsection{Staged DEJMPS Policy}
\label{subsec:staged_dejmps}

Staged DEJMPS separates purification into a background stage and a final stage.
In the background stage, two eligible $B$ pairs are purified without involving the $G$ pair. Promotion to an empty $G$ memory takes precedence over new purification attempts. When at least two eligible $B$ pairs are available,
background purification is attempted with probability $q_{B^*}$, provided the lane has neither an active purification nor a designated $B^*$ pair. If purification succeeds, the retained background pair is designated $B^*$ for use in the final stage. If purification is not attempted, both background pairs are retained. 

Figure~\ref{fig:mGnB_overall}(b) shows the designation of a background memory holding a $B^*$ pair. Background purification requires $n\geq2$ but does not require additional physical memories. Unlike concatenated purification, background purification under staged DEJMPS does not reserve the $G$ memory. If background purification fails, the $G$ pair is not discarded.

In the final stage, the $B^*$ pair is used to purify the $G$ pair. To avoid reserving all $G$ memories serving a communication qubit for purification simultaneously, we limit the number of lanes that can perform final-stage purification concurrently. A lane with eligible $G$ and $B^*$ pairs requests admission, and its $G$ pair remains available for consumption while awaiting admission, provided it remains eligible.

\begin{figure*}[t]
    \centering
    \begin{tikzpicture}[
        state/.style={
            circle, draw, minimum size=22mm,
            inner sep=1.5pt, align=center, font=\small
        },
        every edge/.style={
            draw, -{Stealth[length=2.2mm]}, semithick
        },
        lab/.style={
            font=\footnotesize, align=center, inner sep=2pt
        }
    ]
        \node[state] (buf)  at (0, 0)     {Buffering};
        \node[state] (pur1) at (4.5, 2.4) {Purifying\\$B_i, B_j$};
        \node[state] (hold) at (10.5, 2.4){Holding\\$B^*$};
        \node[state] (wait) at (10.5,-2.4){Awaiting\\admission};
        \node[state] (pur2) at (4.5,-2.4) {Purifying\\$G, B^*$};

        \draw[-{Stealth[length=2.2mm]}, semithick]
            (-1.6, 1.4) node[above, lab] {Initial state}
            -- (buf.135);

        \path
            (buf) edge[loop left, looseness=5]
                node[lab, left]
                {Selected inputs;\\retain $(1 - q_{B^*})$} (buf)
            (buf) edge[bend left=18]
                node[lab, above left]
                {Selected inputs;\\attempt $(q_{B^*})$} (pur1)
            (pur1) edge[bend left=18]
                node[lab, sloped, above]
                {No retained pair} (buf)
            (pur1) edge
                node[lab, above]
                {Success; designate $B^*$} (hold)
            (hold) edge[bend left=12]
                node[lab, sloped, above]
                {$B^*$ expires or is promoted} (buf)
            (hold) edge[bend left=14]
                node[lab, right]
                {$G$ and $B^*$ eligible;\\request admission} (wait)
            (wait) edge[bend left=14]
                node[lab, left]
                {$G$ no longer eligible;\\cancel request} (hold)
            (wait) edge
                node[lab, sloped, above]
                {$B^*$ expires or is promoted;\\cancel request} (buf)
            (wait) edge
                node[lab, below]
                {Admission granted;\\inputs eligible} (pur2)
            (pur2) edge[bend left=18]
                node[lab, below left]
                {Purification ends;\\release slot} (buf);

    \end{tikzpicture}
    \caption{Finite-state machine for staged DEJMPS within a buffering lane of $mGnB$, where $B_i$ and $B_j$ denote the selected background memories. The buffering state denotes the absence of an active purification operation or designated $B^*$ pair. Promotion takes precedence over new purification attempts. Participating memories remain reserved for purification until the protocol terminates, with final-stage purification additionally occupying an admission slot. An eligible $G$ pair remains available for consumption during background purification and while awaiting admission.}
    \label{fig:staged_dejmps_fsm}
\end{figure*}
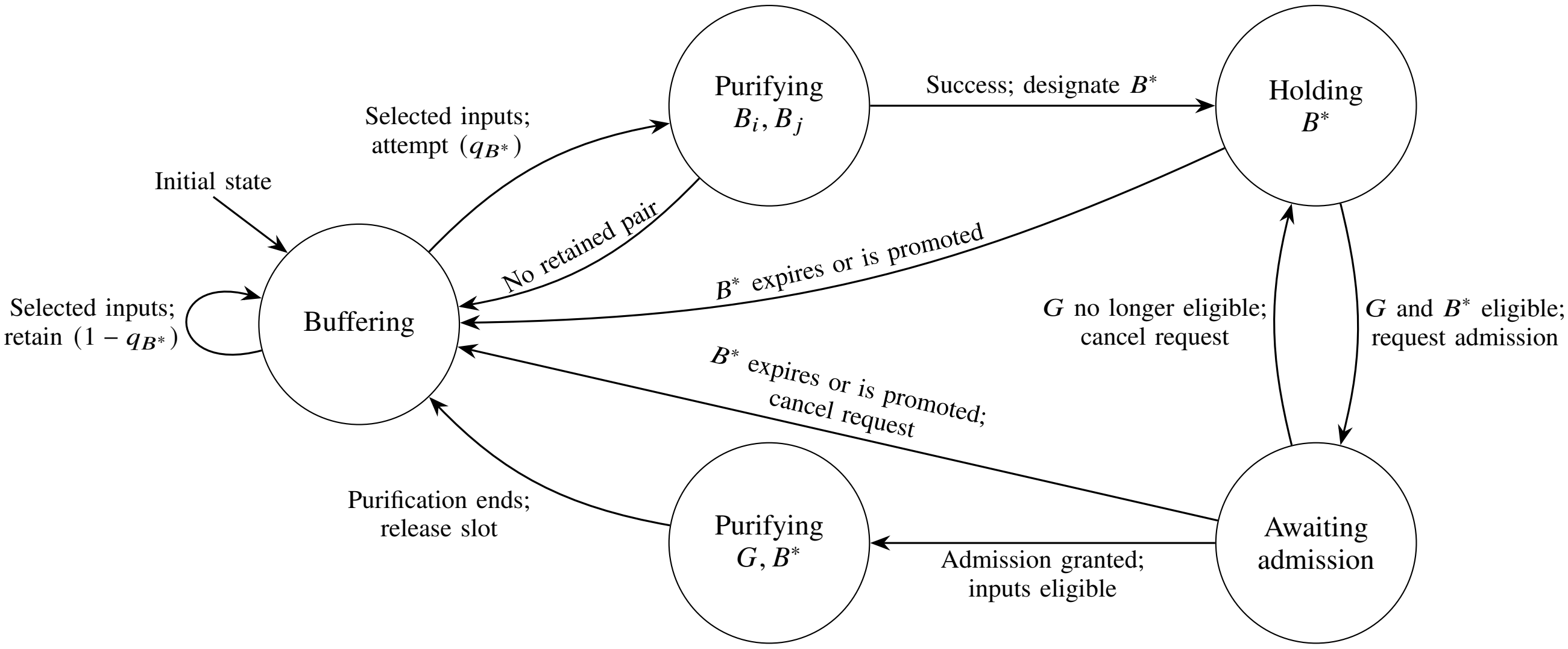

For each communication qubit, we define the time-dependent variable $r(t)$ as the number of lanes admitted to final-stage purification whose purification has not yet terminated at time $t$. The admission limit $r_{\max}$ is a configurable policy parameter satisfying $1\leq r_{\max}<m$. As shown in the staged DEJMPS finite-state machine (see Fig.~\ref{fig:staged_dejmps_fsm}), a lane can begin final-stage purification only if both input pairs remain eligible and $r(t)<r_{\max}$. This ensures that at least $m-r_{\max}$ application-facing memories remain unreserved for purification, although they need not contain eligible pairs.

\subsection{Buffering Without Purification (KEEP)}
\label{subsec:KEEP}

To evaluate entanglement buffering independently of purification, we consider a policy that proactively generates and stores entangled pairs without purification, following the general approach of prior work~\cite{zhan2025acp,zhan2025acp_simulation,inesta_entanglement_2026}. We refer to this policy as KEEP (Keep Entangled pairs for Eventual Promotion). Under regular and concatenated purification with $q=0$, surplus background pairs are still discarded. In contrast, KEEP retains background pairs until they are promoted or expire. When a lane's $G$ memory becomes empty, the eligible background pair with the lowest index is promoted to $G$, freeing a background memory for entanglement generation. Throughout our evaluation, we use KEEP whenever the purification attempt probability is zero ($q=0$ for regular and concatenated purification, or $q_{B^*}=0$ for staged DEJMPS).
\section{Implementation}
\label{sec:det}

We implement the entanglement buffering architecture and policies described in Section~\ref{sec:architecture} using SeQUeNCe (v1.3.1)~\cite{wu2021sequence}, an open-source discrete-event simulator of quantum networks. In this section we describe our network simulation settings, the implementation of buffering and purification policies, and the use of distributed quantum circuits to determine entanglement demand.

\subsection{Quantum Network Simulation}
\label{subsec:network_model}
\label{sec:exp}

We simulate a quantum network link between two nodes connected by equal-length quantum channels to a Bell-state analyzer (BSA) at the midpoint. When multiple communication qubits are used, they share the same BSA for entanglement generation.

Table~\ref{tab:physical_parameters} lists the default simulation parameters. Our choices of detector efficiency~\cite{reddy2020snspd}, memory emission efficiency~\cite{schupp2021interface}, memory coherence time~\cite{stas2022robust}, and raw entangled-pair fidelity~\cite{vanleent2022entangling} are informed by reported experimental results.

\begin{table}[!t]
    \centering
    \footnotesize
    \setlength{\tabcolsep}{4pt}
    \renewcommand{\arraystretch}{1.12}
    \caption{Default network and memory parameters used for our SeQUeNCe simulations.}
    \label{tab:physical_parameters}
    \begin{tabularx}{\columnwidth}{@{} >{\raggedright\arraybackslash}X >{\raggedright\arraybackslash}p{0.34\columnwidth} @{}}
        \toprule
        \textbf{Parameter} & \textbf{Value} \\
        \midrule
        Inter-node distance & $5$~km \\
        Quantum-channel attenuation & $0.2$~dB/km \\
        Entanglement generation protocol & Single-heralded~\cite{wu2021sequence,zhan2025acp} \\
        Bell-state measurement success probability & $0.5$ \\
        Detector efficiency~\cite{reddy2020snspd} & $0.95$ \\
        Detector count rate & $1$~MHz \\
        Memory emission efficiency~\cite{schupp2021interface} & $0.7$ \\
        Memory excitation frequency & $80$~MHz \\
        Raw entangled-pair fidelity & $0.85$ \\
        Memory coherence time, $\tau$~\cite{stas2022robust} & $2$~s \\
        Decoherence model & Isotropic Pauli \\
        Pauli error rates ($X$, $Y$, $Z$) & $1/(3\tau)$ each \\
        Memory cutoff ratio & $0.3283$ \\
        Memory cutoff duration & $656.6$~ms \\
        Classical propagation speed, $v_c$ & $2\times10^8$~m/s \\
        Classical channel delay & $L/v_c$ \\
        \bottomrule
    \end{tabularx}
\end{table}

We use SeQUeNCe's default distance-dependent classical channel delay, $L/v_c$, where $L$ is the length of the corresponding classical channel. At the default inter-node distance of $5$ km, the one-way classical channel delays are $25~\mu\mathrm{s}$ between the nodes and $12.5~\mu\mathrm{s}$ between each node and the BSA.

We use the Bell-diagonal-state formalism, in which a two-qubit state is represented as a mixture of the four Bell states. A Werner state with fidelity $F_0$ has probability $F_0$ of being in the target Bell state and equal probabilities of $(1-F_0)/3$ for each of the other three Bell states~\cite{chung_cross-validation_2026}. We model decoherence using SeQUeNCe's continuous-time Pauli noise model. In SeQUeNCe, the memory coherence time $\tau$ determines the total Pauli error rate $1/\tau$. Under the isotropic noise model specified in Table~\ref{tab:physical_parameters}, each memory independently introduces $X$, $Y$, and $Z$ errors at equal rates of $1/(3\tau)$. This yields a single-qubit depolarizing factor of $e^{-4t/(3\tau)}$. Accounting for decoherence at both nodes, the fidelity of a Werner pair stored for a duration $t$ is

\begin{equation}
    F(t)=\frac{1}{4}
    +\left(F_0-\frac{1}{4}\right)e^{-8t/(3\tau)}.
    \label{eq:memory_decoherence}
\end{equation}

Werner states with fidelity $F\leq0.5$ are separable and therefore cannot serve as an entangled resource~\cite{bennett1996purification}. We use SeQUeNCe's memory cutoff ratio, defined as the cutoff duration $t_{\mathrm{cut}}$ divided by the memory coherence time $\tau$, to limit the storage time of entangled pairs. Using the raw entangled-pair fidelity of $F_0=0.85$ and setting $F(t_{\mathrm{cut}})=0.5$, we obtain

\begin{equation}
    \frac{t_{\mathrm{cut}}}{\tau}
    = \frac{3}{8}\ln\left(\frac{0.85-0.25}{0.5-0.25}\right)
    \approx 0.3283.
    \label{eq:cutoff_ratio}
\end{equation}

This yields a cutoff duration of approximately $656.6$ ms. We apply this cutoff to all memories, irrespective of the buffering policy or the fidelity achieved through purification. Therefore, entangled pairs expire based on their storage time rather than their instantaneous fidelity.

\subsection{Buffering and Purification Policy Implementation}
\label{subsec:buffering_implementation}

For buffered configurations, we configure each node with $Cm(n+1)$ physical memories at initialization. We then use SeQUeNCe's resource reservation mechanism to reserve $m(n+1)$ memories at each node for each communication qubit. Separate reservations allow the buffering policies for different communication qubits to operate independently while sharing the physical resources used for entanglement generation. As part of this work, we contributed a reservation-specific rule registry to SeQUeNCe, allowing entanglement generation and purification rules to be specified for individual reservations.

We use SeQUeNCe's memory state information and notifications of changes in memory availability to implement the buffering policies described in Section~\ref{sec:architecture}. Logical memory roles are maintained independently of physical memory assignments, allowing pair promotion through role reassignment.

We use the Bell-diagonal-state implementations of BBPSSW and DEJMPS, the latter of which we contributed to SeQUeNCe. We evaluate BBPSSW under single-step purification and DEJMPS under regular, concatenated, and staged purification. The scheduling policies described in Sections~\ref{subsec:buffering_policies} and~\ref{subsec:staged_dejmps} determine when each purification step is attempted.

For concatenated purification, we select the $k$ eligible background pairs with the lowest memory indices. The inputs to a concatenated purification sequence are fixed when the sequence begins. Newly generated background pairs cannot join an ongoing sequence.

For background purification under staged DEJMPS, we select the two eligible $B$ pairs with the lowest memory indices. If purification is not attempted, we do not sample $q_{B^*}$ again until the selected input pairs change. This prevents repeated decisions on unchanged inputs from effectively increasing the purification attempt probability. During promotion, we select the eligible ordinary $B$ pair with the lowest memory index, promoting $B^*$ only if no ordinary $B$ pair is eligible.

We implement admission control using a separate first-in-first-out (FIFO) queue for each communication qubit. Admission is granted in queue order, subject to the eligibility and admission constraints described in Section~\ref{subsec:staged_dejmps}.

\subsection{Circuit Timing Framework and Application Workloads}
\label{subsec:consumption}
We develop a circuit timing framework for using quantum circuits as workloads in quantum network simulations. The framework separates the construction of nominal distributed circuit schedules from the determination of operation timings during network simulation. This allows the same circuit to be evaluated under different network conditions and entanglement distribution policies.

We evaluate eight quantum circuits spanning search, optimization, quantum chemistry, and quantum many-body simulation, as listed in Table~\ref{tab:circuits}. We distribute these circuits across two quantum nodes using the Quantum Distributed Interconnect Compiler and Emulator (Q-DICE)~\cite{silver2026qdice}, considering mappings with one and two communication qubits. We retain mappings with two communication qubits only when both are used, yielding twelve workload configurations. Each remote controlled-X (CX) gate requires one entangled pair supplied through its assigned communication qubit.

\begin{table}[htbp]
\centering
\footnotesize
\renewcommand{\arraystretch}{1.15}
\setlength{\tabcolsep}{4pt}
\caption{Quantum circuits and remote CX counts per execution for mappings with one and two communication qubits. N/A indicates that the mapping with two communication qubits uses only one of them. QAOA denotes the quantum approximate optimization algorithm, UCCSD denotes unitary coupled cluster with singles and doubles, VQE denotes variational quantum eigensolver, and GHZ denotes the Greenberger--Horne--Zeilinger state.}
\label{tab:circuits}

\begin{tabularx}{\columnwidth}{@{} >{\raggedright\arraybackslash}X c c c @{}}
    \toprule
    & & \multicolumn{2}{c}{\textbf{Remote CXs per execution}} \\
    & & \multicolumn{2}{c}{\shortstack{Number of\\communication qubits}} \\
    \cmidrule(l){3-4}
    \textbf{Circuit} & \textbf{Qubits} & \textbf{1} & \textbf{2} \\
    \midrule
    Grover's Search~\cite{grover1996}
        & 2 & 2 & N/A \\
    Quantum Fourier Transform (QFT)~\cite{nielsen2010}
        & 4 & 9 & 9 \\
    MaxCut QAOA (4-vertex ring)~\cite{farhi2014qaoa}
        & 4 & 4 & 4 \\
    $\mathrm{H}_2$ Molecular UCCSD~\cite{romero2019uccsd}
        & 4 & 12 & 20 \\
    HPPH Protein-Folding QAOA (1 layer)~\cite{lau1989protein,farhi2014qaoa}
        & 4 & 12 & 19 \\
    Two-Site Fermi-Hubbard (3 Trotter steps)~\cite{hubbard1963}
        & 4 & 24 & N/A \\
    Heisenberg VQE Ansatz (3 layers)~\cite{kandala2017vqe}
        & 4 & 3 & N/A \\
    GHZ-State Preparation~\cite{greenberger1990ghz}
        & 4 & 1 & N/A \\
    \bottomrule
\end{tabularx}
\end{table}

We obtain local gate durations from the superconducting qubit model in QuTiP-QIP~\cite{LAMBERT20261,li2022pulselevelnoisy}. To estimate remote CX gate durations, we use the entanglement-assisted protocol described by Eisert et al.~\cite{eisert2000optimal}, which requires local quantum gates, two measurements, and classical communication in both directions. Assuming these operations are performed sequentially, we calculate the remote CX duration over an inter-node distance $d$ as
\begin{equation}
    t_{\mathrm{remote}}(d) = 2t_{\mathrm{CX}} + t_{\mathrm{H}} + t_{\mathrm{X}} + t_{\mathrm{Z}} + 2t_{\mathrm{meas}} + 2t_{\mathrm{proc}} + \frac{2d}{v_c},
    \label{eq:remote_duration}
\end{equation}
where $t_{\mathrm{CX}}$, $t_{\mathrm{H}}$, $t_{\mathrm{X}}$, and $t_{\mathrm{Z}}$ denote the corresponding local gate durations, $t_{\mathrm{meas}}$ and $t_{\mathrm{proc}}$ denote measurement and per-message processing times, and $v_c$ denotes the classical light propagation speed. We include both correction gates, $X$ and $Z$, to obtain a fixed duration without simulating measurement outcomes. We assume negligible measurement and processing times and use a classical propagation speed of $v_c=2\times10^8$ m/s, corresponding to a propagation delay of approximately $5$ ns/m in optical fiber~\cite{wu2021sequence}. Under these assumptions, a remote CX gate takes approximately $51.453~\mu\mathrm{s}$ at an inter-node distance of $5$ km, excluding entanglement wait time.

\begin{figure}[!t]
    \centering
    \includegraphics[width=\columnwidth]{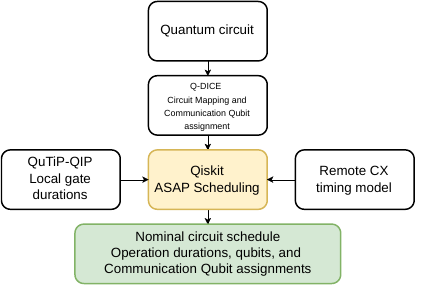}
    \caption{Generation of nominal distributed circuit schedules. Q-DICE determines the distribution of the circuit across quantum nodes and the assignment of remote CX gates to communication qubits. Qiskit schedules the resulting circuit using local gate durations obtained from QuTiP-QIP and remote CX durations calculated using Eq.~\ref{eq:remote_duration}.}
    \label{fig:dqc_pipeline}
\end{figure}

Figure~\ref{fig:dqc_pipeline} illustrates how we construct nominal circuit schedules using the distributed circuit mappings and gate durations through as-soon-as-possible (ASAP) scheduling in Qiskit~\cite{qiskit2024}. Each schedule specifies the gate types, participating qubits, operation durations, and communication qubit assignments for remote CX gates. These schedules assume that entangled pairs are available whenever requested. Rather than replaying requests at their nominal times, our framework uses operation dependencies to determine when entanglement requests are issued during distributed execution.

A gate becomes ready once all preceding gates on its participating qubits have completed. Local gates can then proceed immediately, whereas a remote CX gate must first acquire exclusive access to its assigned communication qubit and obtain an entangled pair. Upon consuming the pair, the remote gate proceeds for the duration given by Eq.~\ref{eq:remote_duration}, releasing the communication qubit upon completion. Gates on independent qubits may continue while a remote gate waits for entanglement.

We schedule gate completions as events on the SeQUeNCe timeline. As gates complete, the framework determines which dependent gates become ready. Notifications of changes in memory availability allow pending entanglement requests to be served, while consumption of entangled pairs affects the availability of pairs for subsequent requests. Therefore, the timing of entanglement requests depends on the progress of both circuit execution and network operations.

\begin{figure*}[!t]
    \centering
    \begin{subfigure}{\linewidth}
        \centering
        \includegraphics[width=\linewidth]{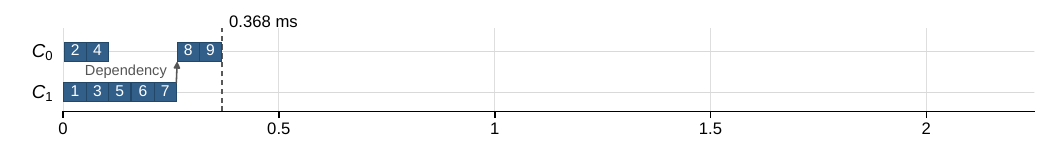}
        \caption{Nominal circuit schedule}
        \label{fig:qft_nominal}
    \end{subfigure}
    \par\smallskip
    \begin{subfigure}{\linewidth}
        \centering
        \includegraphics[width=\linewidth]{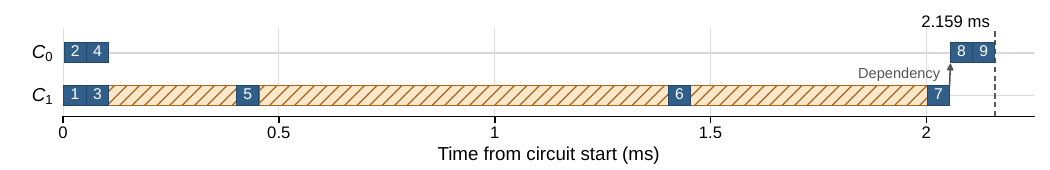}
        \caption{Simulated circuit execution}
        \label{fig:qft_stall_aware}
    \end{subfigure}
    \caption{Remote CX gate timing for QFT with two communication qubits, $C_0$ and $C_1$: (a) nominal schedule assuming immediate entanglement availability and (b) the first of ten circuit executions in an illustrative simulation using KEEP with $1G1B$ per communication qubit, $5$ ms prefill, and a $5$ km inter-node distance. Solid bars represent remote CX gates, hatched regions indicate entanglement wait times, and dashed vertical lines indicate circuit completion. Gates are numbered in nominal start-time order. Local gates are omitted for clarity, but their durations and dependencies are accounted for. The arrows highlight the dependency of gate 8 on gate 7.}
    \label{fig:execution_timing}
\end{figure*}

Figure~\ref{fig:execution_timing} illustrates how entanglement wait times affect circuit execution. In the nominal schedule in Fig.~\ref{fig:execution_timing}(a), gates 1 and 2 can execute concurrently because they operate on disjoint qubits and use different communication qubits. In contrast, gates 5, 6, and 7 operate on the same qubits and must execute sequentially. In the simulated execution in Fig.~\ref{fig:execution_timing}(b), no entangled pair is immediately available when gates 5, 6, and 7 issue their requests. Although all requests from $C_0$ are served immediately, gates 8 and 9 are delayed because they depend on preceding gates involving $C_1$. More generally, a delay in any gate postpones its dependent operations, while independent operations can proceed. Therefore, replaying entanglement requests at their nominal times would not capture the effects of entanglement delivery delays on circuit execution.

Our framework estimates circuit execution times without simulating application quantum states or evaluating circuit output correctness. Since the timing of entanglement requests is derived from circuit dependencies rather than a prescribed request arrival process, the framework can be used to evaluate other entanglement distribution policies independently of the buffering mechanisms proposed in this work.

\section{Simulation Results and Discussion}
\label{sec:results}

In this section we first describe our experimental methodology and performance metrics. Then we examine how memory organization and purification scheduling affect execution time and consumed-pair fidelity, compare memory requirements, and investigate the effect of inter-node distance. All experiments consider entanglement distribution over a single quantum network link (see Sec.~\ref{subsec:network_model}).

\subsection{Experimental Methodology}
\label{subsec:experimental_methodology}

Each simulation consists of $1,000$ consecutive executions of a circuit (shots), with no delay between executions. For buffered configurations, the buffers are initially empty, and a prefill period allows entanglement generation and, where applicable, purification before the first circuit execution. Stored pairs are retained between executions, and entanglement generation and purification may continue throughout circuit execution according to the buffering policy. The simulation terminates when the final circuit execution completes.

We compare staged DEJMPS with regular DEJMPS, KEEP, and on-demand entanglement generation. We also evaluate BBPSSW and concatenated DEJMPS in additional purification comparisons. Under on-demand generation, entanglement generation begins only when the application issues a request, without buffering or purification. This strategy requires one memory per communication qubit per node, whereas buffered configurations require $m(n+1)$. Therefore, comparisons with on-demand generation reflect the performance improvements achieved through proactive generation and, where applicable, purification, at the expense of additional quantum memories. Comparisons between buffered configurations under a fixed memory budget allow us to examine the effects of memory organization and purification scheduling independently of memory capacity.

Table~\ref{tab:sweep_parameters} lists the parameters used in our main evaluation. For staged DEJMPS, we set $r_{\max}=\lfloor m/2\rfloor$ to allow final-stage purification while keeping at least half of the application-facing memories unreserved for purification. We evaluate all three lane-selection policies for architectures with multiple lanes. For $m=1$, lane selection does not affect which pair is supplied to the application, so we evaluate only lowest-valid-index selection. We use round-robin lane selection in most comparisons involving multiple lanes because it most frequently achieves the lowest mean execution time for each buffering policy and communication qubit count.

\begin{table}[!t]

    \centering

    \footnotesize

    \setlength{\tabcolsep}{4pt}

    \renewcommand{\arraystretch}{1.12}

    \caption{Parameters used in the main simulation sweep and additional comparisons.}

    \label{tab:sweep_parameters}

    \begin{tabularx}{\columnwidth}{@{} >{\raggedright\arraybackslash}p{0.52\columnwidth} >{\raggedright\arraybackslash}X @{}}

        \toprule

        \textbf{Parameter} & \textbf{Values} \\

        \midrule

        Number of communication qubits & $\{1,2\}$ \\

        Regular DEJMPS and KEEP $m$ & $\{1,2,3,4,5,6\}$ \\

        Regular DEJMPS and KEEP $n$ (main sweep) & $\{1,2,3\}$ \\

        Additional fixed-memory architectures & $2G5B$, $1G11B$ \\

        Concatenation depth, $k$ (selected comparisons) & $\{2,3\}$ \\

        Staged DEJMPS $m$ & $\{2,3,4,5,6\}$ \\

        Staged DEJMPS $n$ & $\{2,3\}$ \\

        Staged DEJMPS admission limit, $r_{\max}$ & $\lfloor m/2\rfloor$ \\

        Single-step and concatenated purification attempt probability, $q$ & $\{0.01,0.1,0.2,0.5,0.75,0.9,1\}$ \\

        Background purification attempt probability, $q_{B^*}$ & $\{0.01,0.1,0.2,0.5,0.75,0.9,1\}$ \\

        KEEP (no purification), $q$ or $q_{B^*}$ & $0$ \\

        Prefill duration (ms) & $\{0,5,20,50,100\}$ \\

        Lane selection & lowest-valid-index, round-robin, most-recent \\

        Circuit executions per simulation & 1,000 \\

        Independent seed sets per configuration & 10 \\

        \bottomrule

    \end{tabularx}

\end{table}

Our main parameter sweep comprises 356,400 buffered simulation runs and 120 on-demand baseline runs. In a separate experiment, we additionally evaluate $2G5B$ and $1G11B$ to compare all five architectures that use exactly twelve memories per communication qubit per node, namely $6G1B$, $4G2B$, $3G3B$, $2G5B$, and $1G11B$. This experiment comprises 2,760 additional runs across all twelve workload configurations. We evaluate BBPSSW and concatenated DEJMPS in 630 additional runs using three workload configurations selected to contrast the number and distribution of remote CX gates: Grover, QFT, and HPPH lattice QAOA (Table~\ref{tab:circuits}). These comparisons use $4G3B$, $50$ ms prefill, and lowest-valid-index lane selection. We also perform 750 runs across three policies and 25 inter-node distances. These simulation counts include ten independent seed sets per configuration.

We use three performance metrics to compare the evaluated configurations:

\begin{enumerate}
    \item \textit{Total execution time}: The time elapsed from the beginning of the prefill period to the completion of the final circuit execution. In the absence of a prefill period, the measurement begins with the first circuit execution. This metric includes time spent waiting for access to communication qubits and entangled pairs but excludes simulation initialization and network reservation setup and teardown.

    \item \textit{Entanglement wait time}: The time elapsed between issuing an entanglement request and consuming an entangled pair. This excludes time spent waiting for exclusive access to the communication qubit before issuing the request. We calculate the mean and, where applicable, maximum wait time across remote CX gates within each simulation run.

    \item \textit{Mean consumed-pair fidelity}: Following prior work on entanglement buffering~\cite{davies2024buffering,inesta_entanglement_2026}, we average the fidelity of all entangled pairs consumed during a simulation relative to the target Bell state $\ket{\Phi^+}$, accounting for decoherence at both nodes.
\end{enumerate}

The buffering and purification policies do not have access to instantaneous pair fidelities or future entanglement requests. Fidelity values are recorded solely for performance evaluation.

We repeat each simulation configuration using ten independent sets of random seeds for the two nodes, the Bell-state analyzer, and, where applicable, purification decisions. Unless otherwise specified, we report means and $95\%$ confidence intervals computed using Student's $t$-distribution. For paired comparisons, we use the same ten seed sets for both configurations and calculate the difference or percentage change in performance for each matching seed set before computing the mean and confidence interval. A confidence interval for a performance difference or percentage change that excludes zero indicates a statistically significant difference at the nominal $5\%$ significance level for that comparison. Where explicitly stated, percentage reductions are instead calculated directly from the mean execution times of the two configurations. The confidence intervals quantify variation across independent simulation seed sets under fixed simulation parameters. The $1,000$ circuit executions within each simulation run are not treated as independent statistical samples.

\subsection{Impact of Memory Organization}
\label{subsec:architecture_results}

\begin{figure*}[!t]
    \centering
    \captionsetup[subfigure]{font=footnotesize,skip=1pt,justification=centering}
    \includegraphics[width=\textwidth]{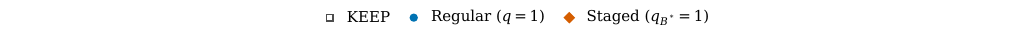}
    \par\vspace{1pt}
    \begin{subfigure}[t]{.325\textwidth}
        \centering
        \includegraphics[width=\linewidth]{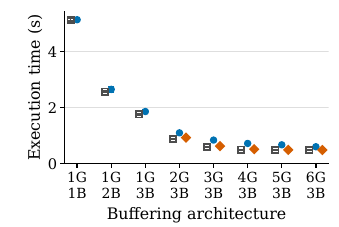}
        \caption{1 communication qubit}
        \label{fig:architecture_time_1}
    \end{subfigure}\hfill
    \begin{subfigure}[t]{.325\textwidth}
        \centering
        \includegraphics[width=\linewidth]{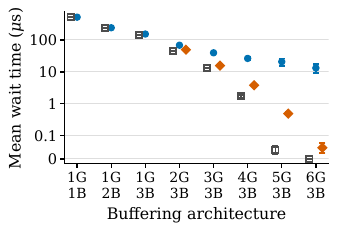}
        \caption{1 communication qubit}
        \label{fig:architecture_wait_1}
    \end{subfigure}\hfill
    \begin{subfigure}[t]{.325\textwidth}
        \centering
        \includegraphics[width=\linewidth]{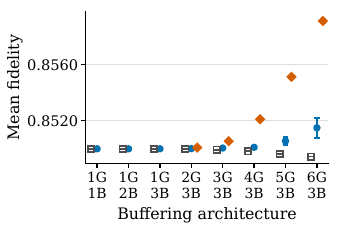}
        \caption{1 communication qubit}
        \label{fig:architecture_fidelity_1}
    \end{subfigure}
    \par\vspace{2pt}
    \begin{subfigure}[t]{.325\textwidth}
        \centering
        \includegraphics[width=\linewidth]{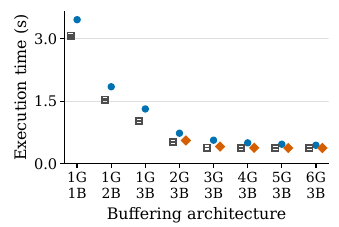}
        \caption{2 communication qubits}
        \label{fig:architecture_time_2}
    \end{subfigure}\hfill
    \begin{subfigure}[t]{.325\textwidth}
        \centering
        \includegraphics[width=\linewidth]{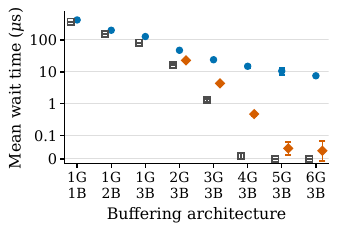}
        \caption{2 communication qubits}
        \label{fig:architecture_wait_2}
    \end{subfigure}\hfill
    \begin{subfigure}[t]{.325\textwidth}
        \centering
        \includegraphics[width=\linewidth]{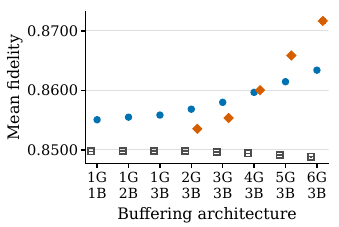}
        \caption{2 communication qubits}
        \label{fig:architecture_fidelity_2}
    \end{subfigure}
    \caption{Execution time, mean entanglement wait time, and mean consumed-pair fidelity for QFT with one and two communication qubits. All configurations use $5$ ms prefill and round-robin lane selection for $m>1$. Regular and staged DEJMPS use $q=1$ and $q_{B^*}=1$, respectively. Panels (b) and (e) use a symmetric logarithmic scale, with a linear region near zero (below $0.1~\mu\mathrm{s}$) to accommodate zero wait times. Error bars indicate $95\%$ confidence intervals. The horizontal axis represents discrete buffering architectures, and markers are horizontally offset for visibility.}
    \label{fig:architecture_results}
\end{figure*}

We first examine the effects of increasing background storage and adding parallel buffering lanes. Figure~\ref{fig:architecture_results} compares single-lane architectures with $n\in\{1,2,3\}$ and parallel architectures with $n=3$ and $m\in\{2,\dots,6\}$.

Figures~\ref{fig:architecture_results}(a) and (d) show that, under regular DEJMPS with $q=1$, increasing background storage from $1G1B$ to $1G3B$ reduces mean execution time from $5.138$ to $1.857$ s and from $3.461$ to $1.313$ s for QFT with one and two communication qubits, respectively. Adding parallel lanes yields further reductions, although these diminish as more lanes are added.

Under staged DEJMPS, the reductions in execution time diminish as more lanes are added (Figs.~\ref{fig:architecture_results}(a) and (d)). At $m=6$, the largest number of lanes evaluated, mean entanglement wait times are below $0.05~\mu\mathrm{s}$ for QFT with both one and two communication qubits (Figs.~\ref{fig:architecture_results}(b) and (e)). Mean consumed-pair fidelity nevertheless continues to increase (Figs.~\ref{fig:architecture_results}(c) and (f)). Thus, for staged DEJMPS at the upper end of the evaluated memory allocations, adding lanes yields smaller execution-time reductions while continuing to improve consumed-pair fidelity.

\begin{figure}[!t]
\centering
\captionsetup[subfigure]{font=footnotesize,skip=1pt,justification=centering}
\includegraphics[width=\columnwidth]{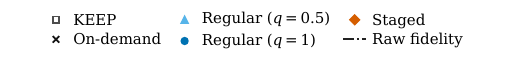}
\par\vspace{1pt}
\begin{subfigure}[t]{.49\columnwidth}
    \centering
    \includegraphics[width=\linewidth]{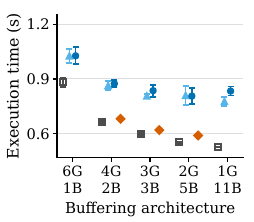}
    \caption{1 communication qubit}
\end{subfigure}
\hfill
\begin{subfigure}[t]{.49\columnwidth}
    \centering
    \includegraphics[width=\linewidth]{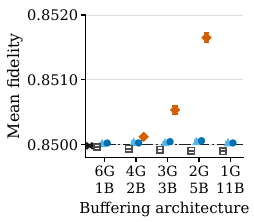}
    \caption{1 communication qubit}
\end{subfigure}
\par\vspace{1pt}
\begin{subfigure}[t]{.49\columnwidth}
    \centering
    \includegraphics[width=\linewidth]{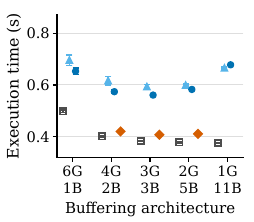}
    \caption{2 communication qubits}
\end{subfigure}
\hfill
\begin{subfigure}[t]{.49\columnwidth}
    \centering
    \includegraphics[width=\linewidth]{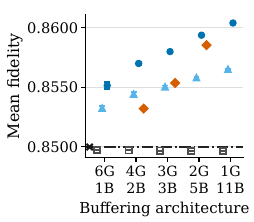}
    \caption{2 communication qubits}
\end{subfigure}
\caption{Execution time and mean consumed-pair fidelity for QFT using twelve memories per communication qubit per node. Buffered configurations use $5$ ms prefill and round-robin lane selection for $m>1$. Regular DEJMPS uses $q\in\{0.5,1\}$, while staged DEJMPS uses $q_{B^*}=1$ and requires $m,n\geq2$. The dash-dotted line denotes the raw entanglement fidelity of $0.85$; all plotted KEEP means are below this value. On-demand generation (cross markers in the fidelity panels) uses one memory per communication qubit per node, with execution times of $5.61\pm0.04$ s (one communication qubit) and $4.60\pm0.03$ s (two communication qubits), outside the displayed time ranges. Error bars indicate $95\%$ confidence intervals. The horizontal axis represents discrete buffering architectures, and markers are horizontally offset for visibility.}
\label{fig:matched_memory}
\end{figure}

Figure~\ref{fig:architecture_results} shows how performance changes as memory capacity increases, but does not isolate the effect of memory organization. To make this distinction, Fig.~\ref{fig:matched_memory} compares five architectures under a fixed allocation of twelve memories per communication qubit per node: $6G1B$, $4G2B$, $3G3B$, $2G5B$, and $1G11B$. Each architecture satisfies $m(n+1)=12$. The $2G5B$ and $1G11B$ configurations are evaluated separately from the main parameter sweep, as described in Section~\ref{subsec:experimental_methodology}.

Figures~\ref{fig:matched_memory}(a) and (c) show that $1G11B$ achieves the lowest mean execution time under KEEP for both QFT configurations. The same result holds across all twelve evaluated workload configurations under the fixed memory constraint (remaining configurations not shown). Since KEEP does not reserve $G$ memories for purification, allocating more memories to background storage is preferable to increasing the number of lanes under these conditions.

The benefits of parallel buffering become apparent when purification is introduced. For QFT with two communication qubits, Figs.~\ref{fig:matched_memory}(c) and (d) show that $3G3B$ under regular DEJMPS with $q=1$ reduces execution time relative to $1G11B$, although at the expense of lower mean consumed-pair fidelity. Under the same memory constraint, staged DEJMPS with $2G5B$ reduces mean execution time by $26.7\%$ relative to regular DEJMPS with $3G3B$ while achieving a higher observed mean consumed-pair fidelity ($0.85855$ versus $0.85800$).

Under the fixed memory allocation, if unpurified entanglement meets application requirements, allocating more memories to background storage under KEEP is preferable for minimizing execution time. When higher-fidelity entanglement is required, coordinating purification across parallel lanes can reduce execution time without increasing memory allocation.

\begin{table}[!t]
    \centering
    \footnotesize
    \setlength{\tabcolsep}{2.6pt}
    \renewcommand{\arraystretch}{1.08}
    \caption{Execution-time comparisons across all twelve workload configurations under a fixed allocation of twelve memories per communication qubit per node, with $5$ ms prefill and round-robin lane selection for $m>1$. Numbers in parentheses indicate the number of communication qubits. The percentage reductions compare $3G3B$ with $1G11B$ under regular DEJMPS at $q=1$, and the fastest staged DEJMPS configuration at $q_{B^*}=1$ with the fastest regular DEJMPS configuration across all evaluated $q$. Negative reductions indicate increases in execution time. Asterisks indicate paired $95\%$ confidence intervals for execution-time differences that exclude zero.}
    \label{tab:fixed_budget_workloads}
    \begin{tabularx}{\columnwidth}{@{} >{\raggedright\arraybackslash}X c c r r @{}}
        \toprule
        & \multicolumn{2}{c}{\textbf{Fastest regular}} 
        & \multicolumn{2}{c}{\textbf{Reduction (\%)}} \\
        \cmidrule(lr){2-3}\cmidrule(l){4-5}
        \textbf{Workload} & $q=0.9$ & $q=1$ & $3G3B$ & Staged \\
        \midrule
        GHZ (1)             & $2G5B$ & $1G11B$ & $-2.8$ & $18.5$ \\
        Grover (1)          & $1G11B$ & $1G11B$ & $-7.8^{*}$ & $18.5$ \\
        $\mathrm{H}_2$ UCCSD (1)
                            & $2G5B$ & $3G3B$ & $11.6^{*}$ & $25.5$ \\
        Heisenberg VQE (1)  & $2G5B$ & $1G11B$ & $-6.6^{*}$ & $20.1$ \\
        HPPH QAOA (1)       & $2G5B$ & $2G5B$ & $3.7$ & $23.6$ \\
        QAOA (1)            & $2G5B$ & $1G11B$ & $-4.6^{*}$ & $21.2$ \\
        QFT (1)             & $2G5B$ & $2G5B$ & $-0.2$ & $23.6$ \\
        Hubbard (1)         & $2G5B$ & $2G5B$ & $-2.5$ & $21.7$ \\
        \midrule
        $\mathrm{H}_2$ UCCSD (2)
                            & $3G3B$ & $3G3B$ & $17.9^{*}$ & $24.0$ \\
        HPPH QAOA (2)       & $3G3B$ & $3G3B$ & $19.9^{*}$ & $24.5$ \\
        QAOA (2)            & $3G3B$ & $4G2B$ & $23.3^{*}$ & $25.4$ \\
        QFT (2)             & $3G3B$ & $3G3B$ & $17.3^{*}$ & $27.3$ \\
        \bottomrule
    \end{tabularx}
\end{table}

Table~\ref{tab:fixed_budget_workloads} extends the execution-time comparison to all twelve workload configurations. Under regular DEJMPS with $q=1$, $3G3B$ reduces mean execution time relative to $1G11B$ by $17.3$--$23.3\%$ across all four workload configurations using two communication qubits. However, neither architecture consistently achieves lower execution time for workload configurations using one communication qubit. Thus, the benefits of parallel buffering also depend on the application workload.

In contrast, staged DEJMPS at $q_{B^*}=1$ achieves lower mean execution times than any evaluated regular DEJMPS configuration under the same memory allocation for every workload configuration, with reductions of $18.5$--$27.3\%$. These percentage reductions are calculated directly from the mean execution times. This demonstrates that changing the purification scheduling policy can improve execution time without increasing the number of quantum memories.

\begin{figure}[!t]
    \centering
    \captionsetup[subfigure]{font=footnotesize,skip=1pt,justification=centering}
    \includegraphics[width=\columnwidth]{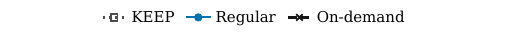}
    \par\vspace{1pt}
    \begin{subfigure}[t]{.49\columnwidth}
        \centering
        \includegraphics[width=\linewidth]{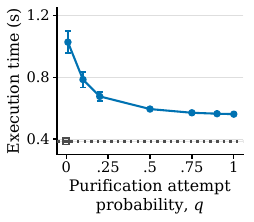}
        \caption{$3G3B$}
    \end{subfigure}
    \hfill
    \begin{subfigure}[t]{.49\columnwidth}
        \centering
        \includegraphics[width=\linewidth]{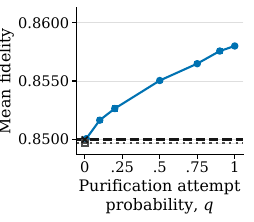}
        \caption{$3G3B$}
    \end{subfigure}
    \par\vspace{1pt}
    \begin{subfigure}[t]{.49\columnwidth}
        \centering
        \includegraphics[width=\linewidth]{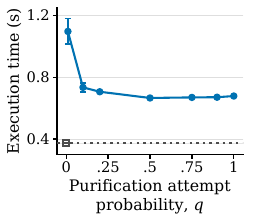}
        \caption{$1G11B$}
    \end{subfigure}
    \hfill
    \begin{subfigure}[t]{.49\columnwidth}
        \centering
        \includegraphics[width=\linewidth]{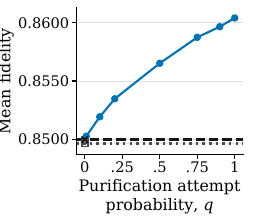}
        \caption{$1G11B$}
    \end{subfigure}
    \caption{Execution time and mean consumed-pair fidelity under regular DEJMPS as a function of purification attempt probability for QFT with two communication qubits using $3G3B$ and $1G11B$. Both architectures use twelve memories per communication qubit per node and $5$ ms prefill, with round-robin lane selection for $3G3B$. KEEP and on-demand generation provide references without purification. The on-demand execution time of $4.60\pm0.03$ s exceeds the displayed time ranges. Error bars indicate $95\%$ confidence intervals.}
    \label{fig:architecture_probability}
\end{figure}

To examine how purification frequency affects the benefits of parallel buffering, Fig.~\ref{fig:architecture_probability} compares $3G3B$ and $1G11B$ across purification attempt probabilities under regular DEJMPS.

Figures~\ref{fig:architecture_probability}(a) and (c) show that regular DEJMPS incurs an execution-time penalty relative to KEEP for both architectures. Unlike KEEP, regular DEJMPS discards background pairs when purification is not attempted. However, the effect of increasing the purification attempt probability depends on the memory organization. For $3G3B$, mean execution time decreases as $q$ increases over the evaluated nonzero attempt probabilities. In contrast, for $1G11B$, the lowest observed mean execution time among the evaluated nonzero attempt probabilities occurs at $q=0.5$. Increasing $q$ from $0.5$ to $1$ increases execution time by $1.9\%$ (paired $95\%$ confidence interval: $1.2$--$2.5\%$). Nevertheless, Figs.~\ref{fig:architecture_probability}(b) and (d) show that mean consumed-pair fidelity improves as $q$ increases for both architectures.

I\~nesta et al.~\cite{inesta_entanglement_2026} show that $q=1$ maximizes mean consumed-pair fidelity for purification policies satisfying their model's fidelity-improvement condition. Our results demonstrate that the purification attempt probability that maximizes fidelity need not minimize circuit execution time. Furthermore, this execution-time and fidelity trade-off depends on how the available memories are organized. Consequently, memory organization and purification scheduling should be considered jointly.

Table~\ref{tab:fixed_budget_workloads} shows that parallel architectures achieve the lowest mean execution time under regular DEJMPS in eleven of the twelve workload configurations at $q=0.9$ and eight at $q=1$. However, distributing memories across parallel lanes does not prevent regular DEJMPS from reserving all application-facing memories simultaneously. We therefore examine whether coordinating purification across these lanes can further reduce execution time.

\subsection{Performance of Staged DEJMPS}
\label{subsec:purification_results}

We now examine whether the choice of purification scheduling policy can reduce execution time without changing the memory architecture. We use $4G3B$ because increasing the number of lanes from four to six under staged DEJMPS requires $50\%$ more memories per communication qubit, but reduces mean execution time by only $6.6\%$ and $0.9\%$ for QFT with one and two communication qubits, respectively (Figs.~\ref{fig:architecture_results}(a) and (d)).

\begin{figure*}[!t]
    \centering
    \captionsetup[subfigure]{font=footnotesize,skip=1pt,justification=centering}
    \includegraphics[width=\textwidth]{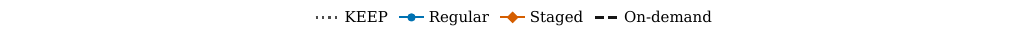}
    \par\vspace{1pt}
    \begin{subfigure}[t]{.325\textwidth}
        \centering
        \includegraphics[width=\linewidth]{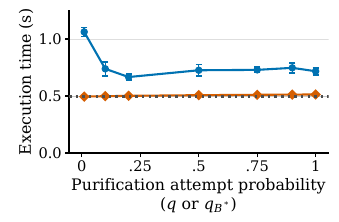}
        \caption{1 communication qubit}
    \end{subfigure}\hfill
    \begin{subfigure}[t]{.325\textwidth}
        \centering
        \includegraphics[width=\linewidth]{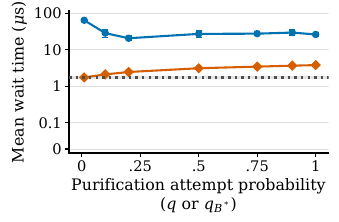}
        \caption{1 communication qubit}
    \end{subfigure}\hfill
    \begin{subfigure}[t]{.325\textwidth}
        \centering
        \includegraphics[width=\linewidth]{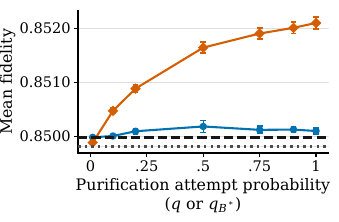}
        \caption{1 communication qubit}
    \end{subfigure}
    \par\vspace{2pt}
    \begin{subfigure}[t]{.325\textwidth}
        \centering
        \includegraphics[width=\linewidth]{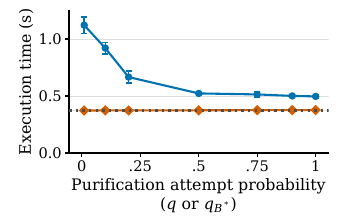}
        \caption{2 communication qubits}
    \end{subfigure}\hfill
    \begin{subfigure}[t]{.325\textwidth}
        \centering
        \includegraphics[width=\linewidth]{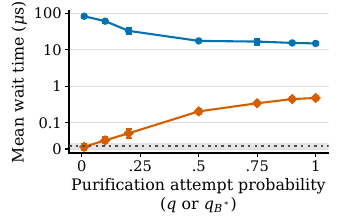}
        \caption{2 communication qubits}
    \end{subfigure}\hfill
    \begin{subfigure}[t]{.325\textwidth}
        \centering
        \includegraphics[width=\linewidth]{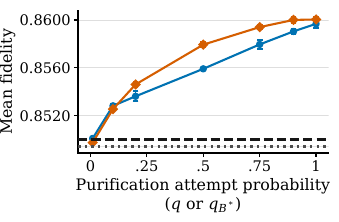}
        \caption{2 communication qubits}
    \end{subfigure}
    \caption{Execution time, mean entanglement wait time, and mean consumed-pair fidelity for QFT using $4G3B$, $5$ ms prefill, and round-robin lane selection. The purification attempt probabilities are $q$ and $q_{B^*}$ for regular and staged DEJMPS, respectively. Panels (b) and (e) use a symmetric logarithmic scale, with a linear region near zero (below $0.1~\mu\mathrm{s}$) to accommodate zero wait times. On-demand generation is shown only in the fidelity panels because its execution and wait times exceed the displayed ranges. Error bars indicate $95\%$ confidence intervals.}
    \label{fig:staged_vs_regular}
\end{figure*}

Figures~\ref{fig:staged_vs_regular}(a) and (d) show that regular DEJMPS incurs a substantial execution-time penalty relative to KEEP, whereas execution times under staged DEJMPS remain close to those under KEEP across the evaluated purification attempt probabilities. Figures~\ref{fig:staged_vs_regular}(b) and (e) further show that staged DEJMPS reduces the time applications spend waiting for entanglement relative to regular DEJMPS. At $q=q_{B^*}=1$, mean entanglement wait times decrease from $26.44$ to $3.81~\mu\mathrm{s}$ and from $14.99$ to $0.48~\mu\mathrm{s}$ for QFT with one and two communication qubits, respectively.
Figures~\ref{fig:staged_vs_regular}(c) and (f) show that increasing $q_{B^*}$ improves mean consumed-pair fidelity under staged DEJMPS. Unlike regular DEJMPS, staged DEJMPS retains background pairs when purification is not attempted and limits the number of $G$ memories simultaneously reserved for purification to $r_{\max}=2$ per communication qubit in $4G3B$. We use $q_{B^*}=1$ in the following comparison because it achieves the highest observed mean consumed-pair fidelity under staged DEJMPS for both QFT configurations.

\begin{figure*}[!t]
\centering
\captionsetup[subfigure]{font=footnotesize,skip=1pt,justification=centering}
\includegraphics[width=\textwidth]{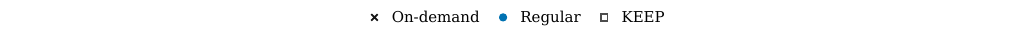}
\par\vspace{1pt}
\begin{subfigure}[t]{.380\textwidth}
    \centering
    \includegraphics[width=\linewidth]{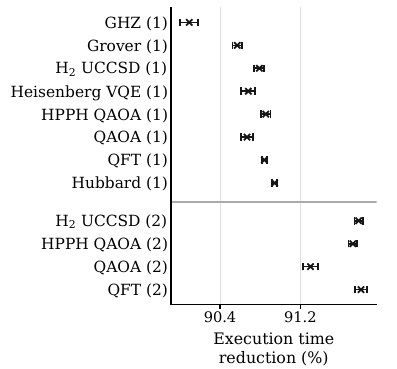}
    \caption{On-demand}
\end{subfigure}
\hfill
\begin{subfigure}[t]{.303\textwidth}
    \centering
    \includegraphics[width=\linewidth]{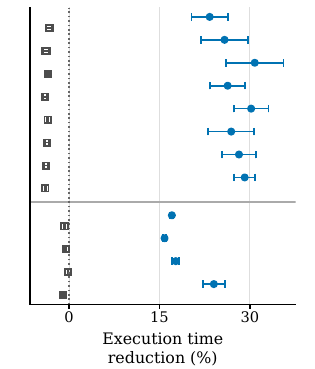}
    \caption{Buffered policies}
\end{subfigure}
\hfill
\begin{subfigure}[t]{.303\textwidth}
    \centering
    \includegraphics[width=\linewidth]{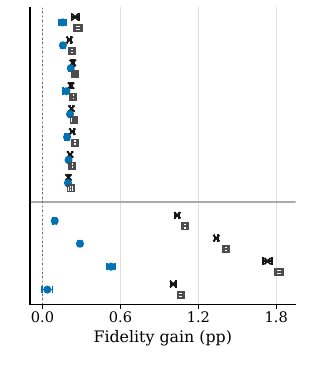}
    \caption{All baselines}
\end{subfigure}
\caption{Comparison of staged DEJMPS against on-demand generation, regular DEJMPS, and KEEP across twelve workload configurations. Numbers in parentheses beside circuit names indicate the number of communication qubits. Buffered configurations use $4G3B$, $5$ ms prefill, round-robin lane selection, and $q=q_{B^*}=1$ for the respective purification policies. Panels (a) and (b) show percentage reductions in execution time, and panel (c) shows fidelity gains in percentage points (pp), relative to each baseline. Positive values favor staged DEJMPS. On-demand generation uses one memory per communication qubit per node and no prefill. Error bars indicate paired $95\%$ confidence intervals.}
\label{fig:cross_workload}
\end{figure*}

Figure~\ref{fig:cross_workload} extends the comparison to all twelve workload configurations using the same memory architecture for the buffered policies. Figure~\ref{fig:cross_workload}(b) shows that staged DEJMPS reduces execution time by $15.8$--$30.8\%$ relative to regular DEJMPS, with paired $95\%$ confidence intervals excluding zero in all twelve comparisons. Figure~\ref{fig:cross_workload}(c) shows that these reductions are achieved without a decrease in observed mean consumed-pair fidelity. The fidelity gains are below $0.53$ percentage points, with the confidence interval including zero for QFT with two communication qubits. The primary advantage of staged DEJMPS over regular DEJMPS is therefore shorter execution time at comparable consumed-pair fidelity, without requiring additional memories.

The comparison with KEEP in Figs.~\ref{fig:cross_workload}(b) and (c) addresses the cost of introducing purification into a buffered system. Across all twelve workload configurations, staged DEJMPS improves mean consumed-pair fidelity by $0.22$--$1.82$ percentage points at an execution-time cost of $0.19$--$4.01\%$. Staged DEJMPS therefore retains much of the execution-time benefit of buffering without purification, while KEEP remains preferable for minimizing execution time when unpurified entanglement meets application requirements.

Figure~\ref{fig:cross_workload}(a) shows execution-time reductions of $90.1$--$91.8\%$ relative to on-demand generation. These reductions are achieved using sixteen memories per communication qubit per node, compared with one under on-demand generation. Therefore, this comparison illustrates the performance gains achieved through proactive generation and purification at the expense of additional quantum memories, rather than isolating the benefits of staged DEJMPS.

\begin{figure*}[!t]
\centering
\captionsetup[subfigure]{font=footnotesize,skip=1pt,justification=centering}
\includegraphics[width=\textwidth]{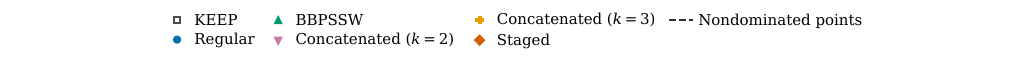}
\par\vspace{1pt}
\begin{subfigure}[t]{.327\textwidth}
    \centering
    \includegraphics[width=\linewidth]{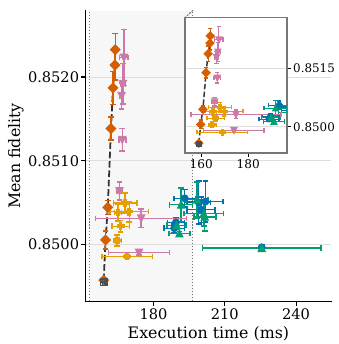}
    \caption{Grover (1 communication qubit)}
\end{subfigure}
\hfill
\begin{subfigure}[t]{.327\textwidth}
    \centering
    \includegraphics[width=\linewidth]{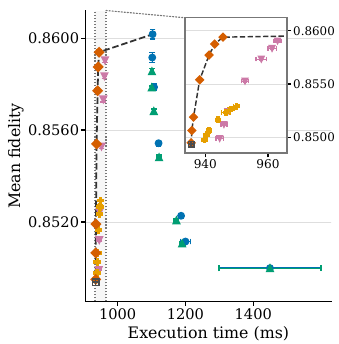}
    \caption{HPPH QAOA (2 communication qubits)}
\end{subfigure}
\hfill
\begin{subfigure}[t]{.327\textwidth}
    \centering
    \includegraphics[width=\linewidth]{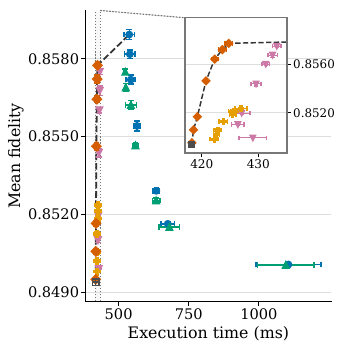}
    \caption{QFT (2 communication qubits)}
\end{subfigure}
\caption{Execution time and mean consumed-pair fidelity for three workload configurations using $4G3B$, $50$ ms prefill, and lowest-valid-index lane selection. The purification policies are evaluated at attempt probabilities $\{0.01,0.1,0.2,0.5,0.75,0.9,1\}$. Dashed lines connect nondominated configurations for each workload. Error bars indicate $95\%$ confidence intervals. Insets magnify the shaded execution-time ranges, while the main plots show all configurations.}
\label{fig:protocol_pareto}
\end{figure*}

To compare staged DEJMPS with other purification protocols and scheduling policies, Fig.~\ref{fig:protocol_pareto} presents the execution time and mean consumed-pair fidelity achieved by BBPSSW, regular DEJMPS, concatenated DEJMPS, staged DEJMPS, and KEEP. A configuration is Pareto-dominated if another evaluated configuration for the same workload achieves no greater mean execution time and no lower mean consumed-pair fidelity, with a strict improvement in at least one metric.

Across the three workload configurations in Figs.~\ref{fig:protocol_pareto}(a)--(c), 21 of the 25 nondominated configurations use staged DEJMPS. The remaining four configurations use regular DEJMPS or KEEP. Every evaluated BBPSSW and concatenated DEJMPS configuration is Pareto-dominated by at least one staged DEJMPS configuration for the same workload. These comparisons are based on observed mean execution times and fidelities.

At maximum purification attempt probabilities, staged DEJMPS achieves mean paired execution-time reductions of $1.81$--$2.17\%$ relative to depth-two concatenated DEJMPS across the three workloads, with absolute differences in mean consumed-pair fidelity below $0.04$ percentage points. Furthermore, increasing concatenation depth from two to three reduces mean consumed-pair fidelity at $q=1$ for all three workload configurations. Additional purification steps therefore do not necessarily improve the fidelity of entanglement supplied to applications.

Figures~\ref{fig:protocol_pareto}(b) and (c) show that regular DEJMPS achieves the highest observed mean consumed-pair fidelity for HPPH QAOA and QFT, respectively. However, its fidelity gains of $0.08$ and $0.12$ percentage points over staged DEJMPS at $q_{B^*}=1$ come with execution-time increases of $16.7$ and $26.6\%$, respectively. KEEP also remains nondominated for these two workload configurations, providing the lowest observed execution times at lower mean fidelities.

These comparisons show that different scheduling policies using the same purification protocol can achieve different execution-time and fidelity trade-offs. Staged DEJMPS accounts for most of the nondominated configurations across the three evaluated circuits, although KEEP and regular DEJMPS remain preferable for certain execution-time and fidelity requirements.

\subsection{Minimum Memory Requirements}
\label{subsec:resource_efficiency}

The preceding results show that staged DEJMPS can reduce execution time without increasing the memory allocation. We now examine whether it can meet the same execution-time and fidelity requirements using fewer memories.

We compare regular and staged DEJMPS within their common parameter space of $m\in\{2,3,4,5,6\}$ and $n\in\{2,3\}$, using the attempt probabilities, prefill durations, and lane-selection policies in Table~\ref{tab:sweep_parameters}. For each of the twelve workload configurations, we evaluate $1,050$ combinations of buffering parameters under each policy, with memory allocations ranging from six to twenty-four memories per communication qubit per node.

For each workload configuration, we use the observed mean execution time and consumed-pair fidelity of every evaluated regular DEJMPS configuration to define a performance target, consisting of a maximum execution time $T_{\mathrm{target}}$ and a minimum consumed-pair fidelity $F_{\mathrm{target}}$. We then search the evaluated configurations of each purification policy to determine the minimum memory allocation satisfying both requirements. For staged DEJMPS, this allocation is

\begin{equation}
    M_{\mathrm{staged}}^* =
    \min_{\substack{x\in\mathcal{X}_{\mathrm{staged}}\\
    T(x)\leq T_{\mathrm{target}}\\
    F(x)\geq F_{\mathrm{target}}}}
    M(x),
    \label{eq:minimum_memory}
\end{equation}

where $\mathcal{X}_{\mathrm{staged}}$ is the set of evaluated staged DEJMPS configurations for the same workload, $T(x)$ and $F(x)$ denote the observed mean execution time and consumed-pair fidelity of configuration $x$, respectively, and $M(x)=Cm(n+1)$ is the number of memories per node. We determine $M_{\mathrm{regular}}^*$ in the same way using the evaluated regular DEJMPS configurations. Comparing these two minimum allocations avoids introducing memory savings attributable solely to a suboptimal choice of regular DEJMPS parameters.

For example, regular DEJMPS using $4G3B$, $q=1$, $5$ ms prefill, and round-robin lane selection achieves a mean execution time of $717.15$ ms and a mean consumed-pair fidelity of $0.85010$ for QFT with one communication qubit. Using the unrounded means as the performance targets, we find that regular DEJMPS requires at least sixteen memories per node, whereas staged DEJMPS satisfies both requirements with twelve memories per node using $3G3B$. This represents a reduction of $25\%$ in memory allocation for the same performance requirements.

\begin{table}[!t]
    \centering
    \caption{Minimum memory requirements of regular and staged DEJMPS across 12,600 performance targets. All targets are feasible under both policies within the evaluated parameter space. Memory savings are reported relative to regular DEJMPS for targets requiring fewer memories under staged DEJMPS.}
    \label{tab:memory_savings}
    \begin{tabular}{@{}lr@{}}
        \toprule
        Outcome / statistic & Value \\
        \midrule
        Staged DEJMPS requires fewer memories & $49.5\%$ \\
        Equal memory requirements & $43.6\%$ \\
        Regular DEJMPS requires fewer memories & $6.9\%$ \\
        \midrule
        Median memory saving & $25\%$ \\
        Minimum memory saving & $6.25\%$ \\
        Maximum memory saving & $50\%$ \\
        \bottomrule
    \end{tabular}
\end{table}

Table~\ref{tab:memory_savings} shows that staged DEJMPS meets $93.1\%$ of the performance targets using no more memories than regular DEJMPS. It requires fewer memories for $49.5\%$ of the targets, with a median saving of $25\%$ among these targets. Counting identical execution-time and fidelity targets for the same workload only once reduces the number of targets from $12,600$ to $10,970$. Staged DEJMPS still meets $92.1\%$ of these targets using no more memories than regular DEJMPS, and the median saving remains $25\%$.

The benefits of coordinating purification therefore extend beyond reductions in execution time. By changing the purification scheduling policy, a system can satisfy the same execution-time and fidelity requirements with fewer quantum memories. However, regular DEJMPS requires fewer memories for some targets, so the preferred policy and memory allocation remain dependent on application requirements.

\subsection{Impact of Inter-Node Distance}
\label{subsec:distance_results}

We next examine whether the performance of staged DEJMPS is maintained under different link distances. We evaluate QFT with two communication qubits at 25 distances spanning data center ($10$--$100$ m), campus ($200$ m--$2$ km), and metropolitan ($3$--$50$ km) networks. Both buffering policies use $4G3B$, $5$ ms prefill, round-robin lane selection, and $q=q_{B^*}=0.9$. We select this attempt probability because increasing $q_{B^*}$ from $0.9$ to $1$ at the default distance of $5$ km improves mean consumed-pair fidelity by less than $0.005$ percentage points. We hold the buffering parameters fixed while varying quantum-channel lengths, classical communication delays, and remote CX durations.

\begin{figure*}[!t]
\centering
\captionsetup[subfigure]{font=footnotesize,skip=1pt,justification=centering}
\includegraphics[width=\textwidth]{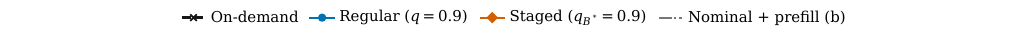}
\par\vspace{1pt}
\begin{subfigure}[t]{.49\textwidth}
    \centering
    \includegraphics[width=\linewidth]{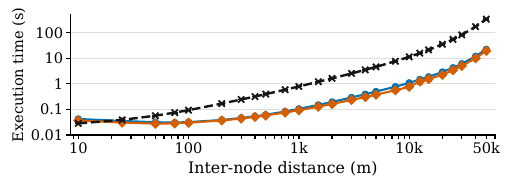}
    \caption{Full distance range}
\end{subfigure}
\hfill
\begin{subfigure}[t]{.49\textwidth}
    \centering
    \includegraphics[width=\linewidth]{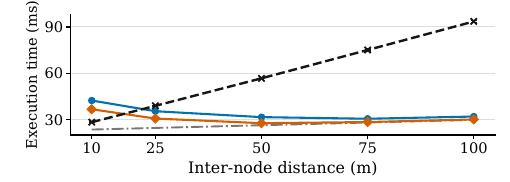}
    \caption{Distances up to 100 m}
\end{subfigure}
\par\vspace{1pt}
\begin{subfigure}[t]{.49\textwidth}
    \centering
    \includegraphics[width=\linewidth]{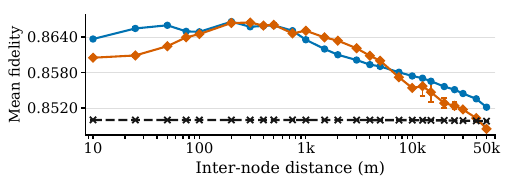}
    \caption{Consumed-pair fidelity}
\end{subfigure}
\hfill
\begin{subfigure}[t]{.49\textwidth}
    \centering
    \includegraphics[width=\linewidth]{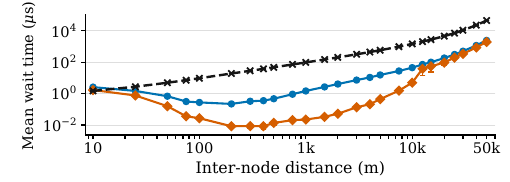}
    \caption{Entanglement wait time}\label{fig:distance_full}
\end{subfigure}
\caption{Effect of inter-node distance on QFT with two communication qubits using on-demand generation, regular DEJMPS, and staged DEJMPS. Buffered configurations use $4G3B$, $5$ ms prefill, round-robin lane selection, and $q=q_{B^*}=0.9$. On-demand generation uses one network memory per communication qubit per node and no prefill. Panel (a) uses logarithmic distance and time axes; panel (b) shows execution time up to $100$ m on linear axes. Panel (d) uses logarithmic distance and waiting-time axes. Error bars indicate $95\%$ confidence intervals. The dash-dotted curve in panel (b) represents the nominal execution time of the $1,000$ circuit executions plus the $5$ ms prefill period.}
\label{fig:distance}
\end{figure*}

Figure~\ref{fig:distance}(a) shows that execution time increases monotonically with distance under on-demand generation, but not under either buffering policy. Figure~\ref{fig:distance}(b) shows that staged and regular DEJMPS achieve their lowest observed mean execution times at $50$ m and $75$ m, respectively. Staged DEJMPS achieves lower mean execution times than regular DEJMPS at all 25 evaluated distances. On-demand generation achieves the lowest mean execution time only at $10$ m, even when the prefill duration is excluded from the buffered configurations.

The nonmonotonic execution-time behavior of the buffering policies reflects the trade-off between entanglement wait times and remote CX gate durations. Longer remote CX gates postpone subsequent dependent requests, increasing the time available for background entanglement generation and purification. Figure~\ref{fig:distance}(d) shows that increasing the distance from $10$ to $50$ m reduces mean entanglement wait time under staged DEJMPS from $1.69$ to $0.16~\mu\mathrm{s}$. Over the same distance range, the nominal execution time of the $1,000$ circuit executions increases from $18.64$ to $21.44$ ms, excluding prefill. However, the excess execution time beyond the nominal execution time and prefill decreases from $13.13$ to $1.31$ ms. Thus, the reduction in excess execution time more than offsets the increase in nominal execution time.

As distance increases further, the contribution of remote CX durations becomes more pronounced. Although both buffering policies achieve their lowest observed mean entanglement wait times at $200$ m, their execution times are higher than at $50$ and $75$ m for staged and regular DEJMPS, respectively. Thus, minimizing entanglement wait time alone does not necessarily minimize circuit execution time.

Figure~\ref{fig:distance}(c) shows that regular and staged DEJMPS achieve their highest observed mean consumed-pair fidelities at $200$ m and $300$ m, respectively. At short distances, increasing remote CX durations provides more time for entanglement generation and purification between dependent requests. However, increasing distance also increases quantum-channel attenuation and classical communication delays, limiting the rate at which fresh and purified entanglement can be supplied. Stored pairs also continue to lose fidelity through decoherence. The observed fidelity maxima reflect these competing effects, although our evaluation does not isolate their individual contributions.

At $50$ km, staged DEJMPS achieves a lower mean execution time than regular DEJMPS ($19.600$ s versus $22.250$ s), but also a lower mean consumed-pair fidelity ($0.84849$ versus $0.85215$). Thus, although staged DEJMPS maintains an execution-time advantage over regular DEJMPS across the evaluated distances, the corresponding fidelity trade-off varies with distance.

These results demonstrate the importance of evaluating entanglement distribution policies in the context of application execution. Even over a single network link, the distances at which execution time and entanglement wait time are minimized and consumed-pair fidelity is maximized need not coincide. Evaluating entanglement delivery latency and fidelity without accounting for circuit execution would not capture these differences.

\subsection{Limitations}

Our evaluation considers a single link between two nodes, workload configurations using one or two communication qubits, and consecutive circuit executions without inter-execution delays. Entanglement routing, swapping, and resource contention in larger networks, as well as delays between circuit executions, may change buffering performance.

Our timing framework does not simulate application quantum states or error propagation, and consumed-pair fidelity therefore does not directly quantify circuit output correctness. Estimated execution times depend on the assumed network parameters and operation durations. Promotion assumes that logical memory roles can be exchanged without additional quantum operations. This requires the communication qubit to have access to any physical memory assigned the $G$ role. We do not model the additional hardware connectivity requirements, losses, or delays associated with realizing such access.

We evaluate staged DEJMPS as a combined policy without isolating background purification, background-pair retention, and admission control. Our results are restricted to the evaluated parameter space and do not establish optimality under other conditions.
\section{Conclusion}
\label{sec:conclusion}

We investigated how quantum memory organization and purification scheduling affect the execution time of distributed quantum circuits and the fidelity of consumed entangled pairs. We developed the $mGnB$ architecture and staged DEJMPS, a purification scheduling policy that separates background purification from purification involving application-facing memories and coordinates purification across parallel lanes. We also developed a circuit timing framework that derives entanglement request timings from distributed circuit mappings, hardware-derived gate durations, and operation dependencies. We implemented and evaluated these mechanisms in SeQUeNCe using twelve workload configurations derived from eight quantum circuits.

Our results show that the benefits of parallel buffering depend on the purification policy. Under a fixed memory budget, allocating more memories to background storage can be preferable when unpurified entanglement meets application requirements, whereas parallel lanes can reduce execution time when purification is frequently attempted. Therefore, memory organization and purification scheduling should be considered jointly.

For $4G3B$ at maximum purification attempt probabilities, staged DEJMPS reduces estimated circuit execution time by $15.8$--$30.8\%$ relative to regular DEJMPS across twelve workload configurations, while maintaining comparable mean consumed-pair fidelity. Compared with KEEP, staged DEJMPS increases mean consumed-pair fidelity by $0.22$--$1.82$ percentage points, with an execution-time increase of $0.19$--$4.01\%$. Across the evaluated minimum-memory comparisons, staged DEJMPS meets $49.5\%$ of the performance targets using fewer memories than regular DEJMPS, with a median saving of $25\%$ among these targets.

Our results across different inter-node distances show that minimizing entanglement wait time does not necessarily minimize circuit execution time. This highlights the importance of accounting for application execution when evaluating entanglement distribution policies. Our circuit timing framework can be used for such evaluations independently of the proposed buffering mechanisms.

Future work will extend our evaluation to larger quantum networks, accounting for entanglement swapping, routing, and resource contention among communicating node pairs. We also aim to develop analytical models for jointly optimizing memory organization and purification scheduling under different entanglement demand patterns.

\section{Data Availability}
The simulation data underlying the figures and tables along with the circuit schedules presented in this work will be made publicly available upon publication.

\section{Code Availability}
The custom simulation and analysis code used in this work will be made publicly available through our group's GitHub repository upon publication.

\section{Acknowledgements}
This research was supported in part through the computational resources and staff contributions provided for the Quest high-performance computing facility at Northwestern University, which is jointly supported by the Office of the Provost, the Office for Research, and Northwestern University Information Technology. R.J.H., J.C., and R.K. acknowledge support from the Argonne National Laboratory Directed Research and Development (LDRD) program. The authors thank the SeQUeNCe development team for their technical assistance and Prof. Jakub Szefer for his valuable discussions and feedback.

\bibliographystyle{ieeetr}
\bibliography{bibliography}


\end{document}